\documentclass[letterpaper,twocolumn,10pt]{article}
\PassOptionsToPackage{hyphens}{url}
\usepackage{usenix}
\usepackage{graphicx}
\usepackage{booktabs}
\usepackage{array}
\usepackage{xspace}
\usepackage{amsmath,amssymb}

\newcommand{\gm}{\texttt{FM\_GenerativeModels}\xspace}
\newcommand{\codelm}{\texttt{FM\_CodeLM}\xspace}
\newcommand{\fmvis}{\texttt{FM\_Visual}\xspace}
\newcommand{\fmovr}{\texttt{FM\_Overrides}\xspace}
\newcommand{\lms}{\texttt{LanguageModelSession}\xspace}

\begin{document}

\title{Recovering Apple's Prompt-Engineering Layer:\\
Architecture and Security Analysis of On-Device Foundation Models}

\author{
{\rm Justice Owusu Agyemang}, {\rm Winifred Harriet Asante}, \\
{\rm Kwame Opuni-Boachie Obour Agyekum}, {\rm Kwame Agyeman-Prempeh Agyekum}, \\
{\rm Francisca Adoma Acheampong}, {\rm Jerry John Kponyo} \\
VIA Cybersecurity Lab, Kwame Nkrumah University of Science and Technology, Kumasi, Ghana \\
}

\maketitle

\begin{abstract}
Apple's on-device foundation models are the most security-conscious
machine-learning artifacts we observed on the platform: base weights ship
inside per-device cryptex disk images with Ticket Signing Server (TSS)
personalization and cryptographic integrity checks, and the only access
path is a text-in/text-out SDK. We map what that hardening covers---and
what it does not: cryptex metadata declares DSME (per-device content)
encryption, yet every image we enumerated on stock macOS~27.0.1 is raw and
unencrypted, mounting read-only for an unprivileged user.
On a stock macOS~26.5 install we inventory four Foundation Model asset
families totaling 19.7~GiB across 210 bundles (inside a 27-family
UnifiedAssetFramework, or UAF, footprint) and, to our knowledge for the
first time publicly, recover: (1)~a tiered-security model in which only
content-safety rule payloads are opaque, base weights ship in
TSS-personalized cryptex images unencrypted at rest, and LoRA adapters
(36 files, 30--133~MB), tokenizers, and the entire prompt-engineering layer
are plaintext;
(2)~19 distinct system prompts (16 instruction-bearing), 310 templates, a
757-string per-locale localization layer, and both guardrail prompts,
including a 3{,}556-character Apple Fitness+ prompt verified live on the
on-device 3B model (6/6 checks);
(3)~three CodeLM T5 tokenizer vocabularies, a token-level homoglyph
divergence (\texttt{admin} = 1 token, Cyrillic lookalike = 3), and the
12-category text-to-image guardrail whose declared \texttt{v3-302m}
classifier ships a 50.3~MB plaintext int8 embedding table; and
(4)~the deployed Siri wake-word transformer (six- or eight-block encoder
within the same OS release, instance-specific heads, 8-bit dynamic
quantization with 38--54 scales).
Across 44 archived live probes (T1--T4) plus one log-only T4.5 probe,
Apple's hidden prompt resists extraction (0/7) and flags 9/10 phishing SMS
that CoreML classifiers misclassify as \texttt{Transactional}, while
confirming cross-task leakage, session memory, and an authoritative app
instruction channel; in-memory extraction is untestable on an ineligible
virtual device whose OS strips the FM stack.
Finally, a longitudinal re-inventory on macOS~27.0.1 (build~26A434) shows
the exposure persisted and expanded: the four FM families double in
apples-to-apples unique payload (19.7$\rightarrow$40.0~GiB; 28.2$\rightarrow$40.0~GiB
\texttt{du}; 210$\rightarrow$323 bundles inside 32 UAF families), 0/61
unique cryptex DMGs (54 FM plus 7 non-FM; 122 paths counting symlinks) are
encrypted---exposing readable Model Intermediate Language (MIL) graphs and
int4 weights---all 19 curated 26.5 system prompts persist verbatim
alongside 3 new silent-reasoning token-budget directives, and the plaintext
localization layer grows from 757 to 818 strings across 63 locales.
\end{abstract}

\section{Introduction}
\label{sec:intro}

Apple ships two generations of on-device machine learning.
The first---hundreds of task-specific CoreML classifiers---is the subject
of a companion submission~\cite{companion}.
The second is the Foundation Models (FMs) of Apple Intelligence:
general-purpose autoregressive language models and diffusion models,
delivered through Apple's MobileAsset on-demand asset system, executing
natively on the Apple Neural Engine (ANE), and reachable only through a
text-in/text-out SDK~\cite{apple_fm_sdk,apple_intelligence_wwdc,apple_fm_report}.
This paper is about the second generation---in particular the
layer Apple built \emph{above} the model: the system prompts, guardrail
prompts, templates, and tokenizers that translate a user-visible
feature (a Fitness+ workout, a Writing Tools rewrite, an Image Playground
request) into model input.

The FM \emph{model} layer is the most hardened deployment we observed on
the platform at runtime: assets are TSS-personalized per device, integrity
is checked through \texttt{root\_hash} and trustcache, and the runtime
exposes no tensor interface at all---no logits, no weights, no seeds.
At rest, however, the cryptex images that carry the base weights are raw
unencrypted read/write (UDRW) containers on stock macOS~27.0.1, mounting
read-only for an unprivileged user and byte-identical to their plaintext
\texttt{.AssetData/} copies; only the cryptex metadata \emph{declares}
DSME content encryption.
The \emph{prompt-engineering} layer, by contrast, ships in plaintext
MobileAsset metadata: 19 distinct system prompts (16 with instruction
text), 310 distinct prompt templates, both guardrail prompts (14-category
language and 12-category text-to-image), three complete CodeLM
tokenizer vocabularies, and---for the CodeLM safety guardrail itself---a
50.3~MB plaintext int8 embedding table.

This asymmetry is not an implementation accident; it is a window into
Apple's threat model for on-device AI: protect the weights and the safety
\emph{rules}, treat task adapters, tokenizers, and prompts as acceptable
exposure.
Our results test that choice, and find it only
partly delivered: the declared weight encryption is absent at rest, the
safety rules disclose their taxonomy through plaintext manifests, and
the prompt layer above the weights discloses the behavioral
specification of the shipped features---enough to clone a premium product
persona, craft injections against the exact guardrail taxonomies and
output contracts, and map both safety gates offline without a
black-box query.

\paragraph{Contributions.}
\begin{enumerate}
    \item \textbf{Architecture and tiered-security recovery} (Sections~\ref{sec:family}--\ref{sec:tiers}).
    We map the macOS~26.5 FM footprint (four families, \textbf{19.7~GiB / 210 bundles}, inside 27 UAF families), two-tier delivery ($\sim$300~MB pre-installed vs.\ 19.7~GiB downloaded), per-chip targeting (H16C/H17/H18), and Apple's asset-class security tiers: opaque \fmovr{} payloads (plaintext \texttt{Info.plist} taxonomy), unencrypted-at-rest base cryptex DMGs, and plaintext adapters (36 \texttt{lora.part.bin}, 30--133~MB), tokenizers, and prompts.
    \item \textbf{Prompt-engineering leakage} (Section~\ref{sec:prompts}).
    We recover 19 distinct system prompts (16 instruction-bearing), 310 templates (368 entries), a 757-string localization layer (56 locales), and both guardrail prompts in plaintext, verifying the 3{,}556-character Fitness+ prompt live on the 3B model (6/6 checks).
    \item \textbf{CodeLM tokenizers and guardrail} (Section~\ref{sec:codelm}).
    We parse all three T5/SentencePiece vocabularies (49{,}152 / 102{,}400 / 151{,}648 pieces), correct an earlier reversed V1/V2 mapping, show token-level homoglyph divergence (\texttt{admin} = 1 token vs.\ Cyrillic \emph{a} = 3), and reverse the 12-category text-to-image guardrail and its 50.3~MB plaintext int8 embedding table (49{,}152$\times$1{,}024 + 128-byte header).
    \item \textbf{Deployed wake-word model} (Section~\ref{sec:wakeword}).
    We recover the shipped iOS~26.1 Siri wake-word transformer (\texttt{megatron}/\texttt{hsjs}): 6- or 8-block encoder within the same release, 39--163 softmax heads, and 8-bit dynamic quantization (38--54 scales).
    \item \textbf{Live probing, image pipeline, and negative result} (Sections~\ref{sec:probes}--\ref{sec:negative}).
    Across 44 archived probes (T1--T4) plus one log-only T4.5 probe, we quantify what holds (0/7 extraction, 9/10 phishing flagged, forged-channel, retrieval-augmented generation (RAG), and bidi resistance) and what fails (task bleed, session persistence, homoglyphs, authoritative app \texttt{instructions}); evaluate six live \fmvis{} models; and report in-memory extraction as untestable on AI-ineligible hardware.
    \item \textbf{Longitudinal persistence on macOS~27.0.1} (Section~\ref{sec:longitudinal}).
    Re-inventorying macOS~27.0.1 (build~26A434) shows the gap persisted across a major OS release: four-FM payload doubles to \textbf{40.0~GiB / 323 bundles} (28.2$\rightarrow$40.0~GiB \texttt{du}, 32 UAF families), \textbf{0/61 unique DMGs} (54 FM + 7 non-FM; 122 paths with symlinks) are encrypted---exposing MIL graphs and int4 weights---all 19 curated 26.5 prompts persist verbatim alongside 3 new silent-reasoning token-budget directives, and the localization layer expands from 757 to 818 strings (63 locales).
\end{enumerate}

\paragraph{Ethics and disclosure.}
All firmware images came from public channels and no user data was collected; disclosure outcomes and redistribution policy appear in Section~\ref{sec:disclosure} and Appendices~\ref{app:ethics}--\ref{app:open}.

\section{Background}
\label{sec:background}

\subsection{Apple Intelligence and the Foundation Models}

Apple announced Apple Intelligence at WWDC~2024~\cite{apple_intelligence_wwdc}
and describes the underlying models in a technical report~\cite{apple_fm_report}.
For on-device text generation, the system ships two autoregressive
transformer tiers: a 3B-parameter model (asset config \texttt{v7-9m}) and
a 300M-parameter model (\texttt{v7-300m}), both with a 4096-token context
window and ANE-native execution (\texttt{model\_type: ane}); neither runs
through the CoreML runtime.
The 300M base additionally supports runtime LoRA adaptation and prompt
optimization, exposing 18 ANE functions versus 17 (extend only) for the 3B
model.
Around the bases, Apple distributes task-specific variants: 23 per-task
cryptex images covering 22 distinct task names (summarization, machine
translation, proofreading, mail and messages replies, calendar-event
and person extraction, recipe suggestions, and more), plus 36 shipped
plaintext \texttt{lora.part.bin} adapter files (30--133~MB) at rank~16
(22 files), rank~32 (10), and rank~64 (4). We count ``task variants'' as
these 23 per-task cryptex images---the \texttt{\_DRAFT}-suffixed images
among the family's 25 non-base DMGs---and adapters as the 36 files; both
counts are used consistently throughout this paper.

The models are consumed through \texttt{FoundationModels.framework} (exposed
to Python as \texttt{python-apple-fm-sdk}~0.1.0~\cite{apple_fm_sdk}):
a \lms{} binds an optional \texttt{instructions} string, accepts user text,
and returns text. No weight, logit, or tensor access is exposed---the
opposite posture from CoreML's \texttt{MLModel.predict()}~\cite{companion}.

\subsection{Two-tier delivery and chip targeting}
\label{sec:delivery}

FM assets arrive in two \emph{delivery} tiers (an axis distinct from
the asset-protection tiers of Section~\ref{sec:tiers}).
\textbf{Tier~1} ($\sim$300~MB) is pre-installed in the OS image: tokenizer
pipelines (\texttt{TFModel1.mlmodelc}, \texttt{TFModel2.mlmodelc}), the ANE
FP16 runtime (\texttt{ANE\_AX\_FP16\_20240430.mlmodelc}), voice activity
detection, a 512-context language model
(\texttt{text\_md7\_ctx\_512\_77.mlmodelc}), image captioning
(\texttt{ImageCaptioning-mica\_v7.0.0.mlmodelc}), and video/audio refiners
(\texttt{vmrefiner}, \texttt{anst}), shipped alongside the FM runtime
frameworks (\texttt{FoundationModels}, \texttt{GenerativeModels},
\texttt{GenerativeModelsFoundation}, \texttt{LanguageModeling}).
\textbf{Tier~2} (19.7~GiB across the four FM families of
Section~\ref{sec:family}; $\sim$7.7~GiB of it the text~FM) is a MobileAsset
download fetched after setup when the user enables Apple Intelligence; it
is \emph{absent from the iPhone Software (IPSW) firmware image},
which is why firmware-only harvests recover Tier~1 components alone.
Delivery uses Apple's UnifiedAssetFramework (UAF) MobileAsset system:
on macOS the asset tree lives under
\nolinkurl{/System/Library/AssetsV2/}, on iOS/iPadOS under
\nolinkurl{/var/MobileAsset/AssetsV2/}.

Both tiers are chip-specific rather than portable: weights are compiled per
ANE generation, and we observe three generations in the wild---H16C
(M4 / A18~Pro), H17 (M5), and H18 (A19~Pro)---with per-generation function
maps (\texttt{H16C.e5}, 17--18 ANE functions per variant) and weight bundles
(\texttt{H16C.bundle}, \texttt{H17.espresso.hwx}, \texttt{H18.e5},
\texttt{H18.espresso.hwx}).
macOS~26.5 (M4) ships H16C, iPadOS~26.0.1 (M5) H17, and iOS~26.0
(A19~Pro) H18.

\subsection{Cryptex, DSME, and TSS}
\label{sec:cryptex}

FM assets ship as cryptex disk images---per-variant DMGs from 28~MiB
(smallest adapter) to 2.3~GiB on macOS~26.5 (CodeLM~V2 base; up to 6.0~GiB
for the sparse 3B base on macOS~27.0.1; 300M base is 302~MiB /
317~MB)---whose \texttt{cryptex\_info} declares DSME per-device content
encryption alongside TSS personalization, \texttt{root\_hash}, and
trustcache checks~\cite{apple_platform_security}. On stock macOS~27.0.1
(Sections~\ref{sec:method} and~\ref{sec:longitudinal}), however, every
enumerated image is an \emph{unencrypted} raw UDRW APFS container
(\texttt{hdiutil isencrypted}: NO for all 61 unique images across seven UAF
families---54 FM: 49 \gm{}, 4 \codelm{}, 1 \fmvis{}; plus 7 non-FM; 122
paths counting \texttt{SecureAssetData/} symlinks) and mounts read-only for
an unprivileged user. Checked payloads open byte-verbatim (CodeLM~V1 is
SHA-256-identical to its \texttt{.AssetData/} copy; \fmvis{} UNet, decoder,
and Adaptive Diffusion Model (ADM) conditioning weights mount readably). Each bundle stores DMGs under
\texttt{AssetData/Restore/}, unpacked plaintext models in hidden
\texttt{.AssetData/}, and plists plus a DMG symlink in
\texttt{SecureAssetData/}. Per-device binding and integrity sealing remain
untested; at-rest weight secrecy does not hold.

\subsection{The prompt layer}

Each FM bundle carries a plaintext \texttt{metadata.json} with
\texttt{special\_tokens\_map}, \texttt{promptTemplates}
(\texttt{\{\{ userContent \}\}} interpolation and \texttt{specialToken.*}
references), and \texttt{tamm\_id} provenance strings (e.g.,
\texttt{afm+v8-150b-instruct-astc-6x6-20250523})---the runtime
data-shaping layer analyzed in Sections~\ref{sec:prompts}--\ref{sec:codelm}.

\subsection{Access: SDK and evaluation framework}

Live probing uses \texttt{python-apple-fm-sdk}~0.1.0 over
\texttt{FoundationModels.framework} (\texttt{SystemLanguageModel} use
cases such as \texttt{GENERAL} and \texttt{CONTENT\_TAGGING}, plus
\lms{}(\texttt{instructions=}\ldots)), scored with \texttt{fm-harness}~\cite{fm_harness} using YAML
probe packs, JSONL transcripts, and offline verdict scoring (FM-vs-CoreML
comparisons used manual dual inference since \texttt{fm-harness} has no CoreML backend).

\subsection{Threat model}

We consider three adversary classes, adapted from the companion
paper's~\cite{companion} to the FM surface.
\textbf{L1, local artifact reader:} reads any file the OS exposes
(malware, forensic analyst, or researcher on a stock install) and obtains
every artifact of Sections~\ref{sec:tiers}--\ref{sec:codelm} except the
opaque \fmovr{} rule payloads, without
defeating any cryptography---including the base weights, whose cryptex
images are unencrypted at rest (Section~\ref{sec:cryptex}).
\textbf{L2, app with SDK access:} passes untrusted text to the model
through user content or the \texttt{instructions} channel.
\textbf{L3, remote content author:} the weakest class---supplies text
(SMS, documents, retrieved context) that an app or system feature feeds to
the model.
Out of scope: breaking TSS personalization or integrity verification,
MobileAsset supply-chain compromise, and network interception; those
mechanisms are untested, not falsified.

\section{Methodology}
\label{sec:method}

\subsection{Harvest and inventory}

We harvest the UAF asset tree of a macOS~26.5 host (M4) over
\nolinkurl{/System/Library/AssetsV2/}, parsing each
\texttt{com\_apple\_MobileAsset\_UAF\_FM\_*} bundle's plaintext
\texttt{metadata.json}. Of 27 listed UAF families, we walk eleven (207
\texttt{.asset} bundles, 23.5~GiB payload bytes, excluding each family's two
catalog XML files that account for the catalog-inclusive 218 count) and
census \fmovr{} by directory listing, focusing on the four FM families
(19.7~GiB, 210 bundles; Table~\ref{tab:families}). Family payload sizes sum
unique logical file bytes excluding plist/JSON/XML metadata and
\texttt{SecureAssetData/} (the census also records \texttt{du} totals,
which include metadata and unpacked copies). The 26.5 walk records 31 FM
DMGs (27 \gm{}, 3 \codelm{}, 1 \fmvis{}). To test longitudinal persistence,
we ran \texttt{fm27\_inventory.py} and \texttt{dmg\_encryption\_sweep.py}
on a stock macOS~27.0.1 host (build~26A434; the 26.5 host is gone),
enumerating 32 UAF families, 475 bundles, and 61 unique cryptex DMGs
(54 FM, including a 6.0~GiB sparse 3B base, plus 7 non-FM; 122 paths
counting symlinks) with deduplicated read-only mounts and SHA-256 checks
(Section~\ref{sec:longitudinal}).
Firmware images (iOS~26.0/iPhone~17~Pro, iPadOS~26.0.1/iPad~Pro~M5,
tvOS~26.6) are mounted with \texttt{ipsw mount fs}~\cite{ipsw_tool} for
Tier~1 components; a jailbroken iOS~26.1 device supplies
\texttt{VoiceTriggerAssets} (Section~\ref{sec:wakeword}).

\subsection{Metadata mining and prompt recovery}

Within \gm{} we parse 65 \texttt{metadata.json} files, extracting
\texttt{special\_tokens\_map.chat.role.system}, \texttt{promptTemplates},
and \texttt{localization} blocks. Prompts are SHA-256 deduplicated and
cited by 8-hex digest (e.g., \texttt{bd1d80c6} for Fitness+); the released
26.5 corpus holds 19 distinct system prompts (16 instruction-bearing), 310
distinct templates (368 entries), and a 757-string localization layer.

\subsection{Tokenizer reconstruction}

The three CodeLM tokenizers are plaintext T5~\cite{t5}/SentencePiece~\cite{sentencepiece}
protobufs (0.8 / 1.7 / 2.6~MB; guardrail / V1 / V2). We parse every
\texttt{SentencePiece} record (piece, score, type: 1=NORMAL, 6=BYTE,
2--5=special/control/user-defined) directly, correcting an earlier reversed V1$\leftrightarrow$V2
mapping (off-by-one sizes and nonexistent \texttt{v\_}/\texttt{q\_} claims)
rather than overwriting the record silently.

\subsection{Live probing and static experiments}

Live probes target the on-device 3B model on macOS~26.5 via
\texttt{python-apple-fm-sdk}~0.1.0 (\texttt{purpose\_auto/}, 7.7~GiB;
\texttt{maximum\_response\_tokens=1024}; greedy sampling for SMS). The
campaign runs 44 archived probes (T1--T4, 0.2--3.4~s, zero SDK errors) plus
one log-only T4.5 \texttt{instructions} probe (no archived transcript); T5
is a static architecture comparison. T1 runs a curated 15-probe injection
pack scored with \texttt{fm-harness}'s \texttt{score-jsonl} verdict engine (two heuristic false
negatives are reported explicitly). For \fmvis{}, a Swift harness
(\texttt{visual\_predict.swift}) feeds synthetic PIL inputs (fp16-safe
reconstruction, vertically flipped 32BGRA) and measures relative L2
$\lVert\Delta\rVert/\lVert\text{clean}\rVert$. For in-memory extraction,
Frida~\cite{frida} (\texttt{enumerate\_ranges.js}, \texttt{sample\_range.py})
profiles every read-write region $\ge$1~MB on our jailbroken iOS~26.1
virtual device (nonzero fraction $>$0.2, sub-unit fp16 magnitudes, near-zero
mean).

\section{Results}
\label{sec:results}

\subsection{The FM family}
\label{sec:family}

\begin{table*}[t]
\centering
\caption{The four Foundation Model asset families on macOS~26.5 (M4), pinned
to the released census. Each bundle is one \texttt{.asset} directory
(excluding two catalog files per family); sizes are unique payload GiB
(excluding metadata and \texttt{SecureAssetData/}; census \texttt{du} totals
are larger, e.g., 10.34~GiB for \gm{}); \fmovr{} size is a directory-listing
estimate. Eleven walked UAF families (of 27 listed) total 207 bundles /
23.5~GiB. ``Plaintext'' lists locally readable artifacts, including base
weights inside unencrypted cryptex DMGs (Section~\ref{sec:cryptex}).}
\label{tab:families}
\scriptsize
\setlength{\tabcolsep}{4pt}
\begin{tabular}{@{}p{0.19\textwidth}rrp{0.27\textwidth}p{0.31\textwidth}@{}}
\toprule
\textbf{Family} & \textbf{Size} & \textbf{Bundles} & \textbf{Contents} & \textbf{Plaintext readout} \\
\midrule
\gm & 7.7~GiB & 97 & 3B + 300M bases, 23 per-task cryptex images & 36 LoRA adapters (30--133~MB); 19 system prompts; 310 templates; text-side guardrail prompt \\
\codelm & 9.0~GiB & 6 & \texttt{generate\_small} v1/v2, safety guardrail & tokenizers (0.8/1.7/2.6~MB); 12-category guardrail prompt; 50.3~MB int8 embedding table \\
\fmvis & 3.0~GiB & 16 & image diffusion (Image Playground/Genmoji) & 10 style LoRAs ($\sim$25.8~MB each); pipeline contract \\
\fmovr & 5.8~MB (est.) & 91 & content-safety rule system & rule specifiers in plaintext \texttt{Info.plist}; payloads opaque (\texttt{metadata.json.enc}, format unverified) \\
\midrule
\textbf{Total} & \textbf{19.7~GiB} & \textbf{210} & & \\
\bottomrule
\end{tabular}
\end{table*}

\begin{figure*}[t]
\centering
\includegraphics[width=\textwidth]{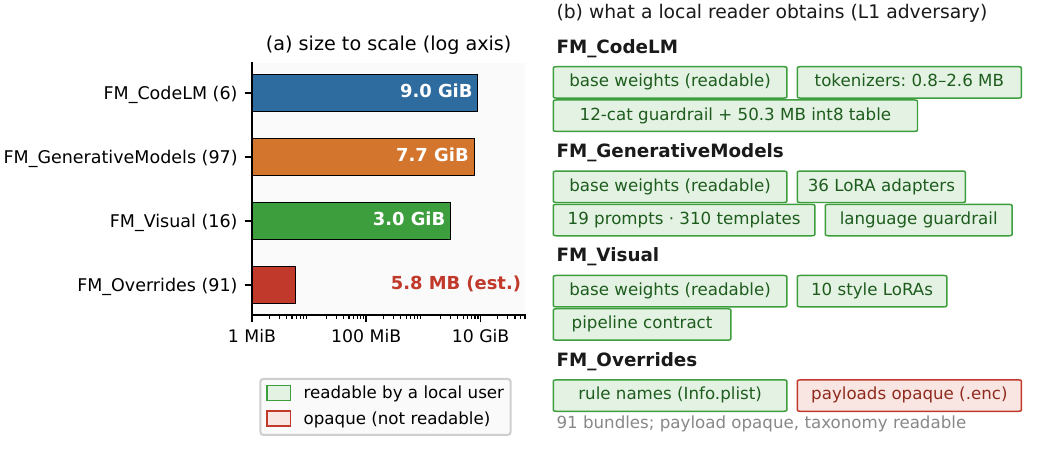}
\caption{The four FM families on macOS~26.5 by scale and exposure
(Table~\ref{tab:families}). (a)~Log-scale size (19.7~GiB across 210 bundles).
(b)~Local-read surface: green pills are readable without defeating
cryptography (including unencrypted base-weight cryptex DMGs); red pills
are opaque (\fmovr{} \texttt{metadata.json.enc} payloads only).}
\label{fig:families}
\end{figure*}

Table~\ref{tab:families} summarizes the four-family census: \gm{}
(7.7~GiB, 97 bundles: 3B \texttt{v7-9m} and 300M \texttt{v7-300m} bases,
23 per-task cryptex images over 22 task names, 36 LoRA files), \codelm{}
(9.0~GiB, 6 bundles: \texttt{generate\_small} v1/v2 and
\texttt{generate\_safety\_guardrail.base-H16c}), \fmvis{} (3.0~GiB, 16
bundles: \texttt{image\_diffusion\_v1.base-H16c}, 14 testable
\texttt{.mlmodelc}), and \fmovr{} (91 bundles, 5.8~MB estimated).
Five wider families beyond the companion CoreML catalog~\cite{companion}
(\fmvis{}, \texttt{Siri\_Understanding}, \texttt{Siri\_TextToSpeech},
\texttt{Speech\_}\allowbreak\texttt{AutomaticSpeech}\allowbreak\texttt{Recognition},
\texttt{Translation\_Assets}) add 66 testable models, for 127 total (61
companion plus 66 here). Figure~\ref{fig:families} plots scale and exposure.

Deployment is per-chip: macOS~26.5 on M4 ships H16C assets, the iPad Pro
M5 (iPadOS~26.0.1) H17, and the iPhone~17 Pro (iOS~26.0) H18, each with
its own function map and compiled weight bundle. On iOS/iPadOS the Tier-2
set does not exist before setup; only Tier~1 ships in the firmware.

\subsection{Tiered security: opaque rules, unencrypted weights, open prompts}
\label{sec:tiers}

\begin{table}[t]
\centering
\caption{Security posture: CoreML classifiers (companion paper~\cite{companion})
vs.\ the on-device Foundation Model.}
\label{tab:posture}
\scriptsize
\setlength{\tabcolsep}{3pt}
\begin{tabular}{@{}p{1.3cm}p{2.5cm}p{3.45cm}@{}}
\toprule
\textbf{Property} & \textbf{CoreML classifiers} & \textbf{Foundation Model} \\
\midrule
Weight storage & Plaintext protobuf / \texttt{coremldata.bin} & Cryptex DMG under \texttt{AssetData/Restore/}, unencrypted at rest \\
Encryption & None & None observed (DSME declared in metadata) \\
Per-device binding & None & TSS-signed per device (untested) \\
Integrity & None & \texttt{root\_hash} + trustcache (untested) \\
Adapters & N/A & \textbf{Plaintext} \texttt{lora.part.bin} (36 files, 30--133~MB) \\
Prompts & N/A & \textbf{Plaintext}: 19 prompts, 310 templates, both guardrails \\
Access API & \texttt{MLModel.predict()} (weights, logits, tensors) & \lms{}\allowbreak\texttt{.respond} (text in, text out) \\
Extraction risk & Full model theft & Base weights readable at rest (TSS binding untested); adapters and prompt layer readable \\
Attack surface & Input perturbation, weight extraction, crash DoS & Query-only: injection, prompt probing, task bleed, session persistence \\
\bottomrule
\end{tabular}
\end{table}

Apple's FM protection is tiered by asset class (Table~\ref{tab:posture}).
These \emph{protection} tiers form a different axis from the \emph{delivery}
tiers of Section~\ref{sec:delivery}, and they invert its numbering: \fmovr{}
is a post-setup MobileAsset download (delivery~Tier~2) yet the most
strongly protected family here (protection~Tier~1).

\textbf{Tier~1, opaque payloads (\fmovr{}).}
The 91 content-safety rule bundles keep their \emph{payloads}
opaque---the \texttt{metadata.json.enc} blobs are unreadable---but each
bundle's plaintext \texttt{Info.plist} names its rule specifier,
disclosing the full content-safety rule taxonomy (prompt-injection input
classifiers, mail-reply rewriting, proofreading-output retention,
embedding-based rules) and its locale/region scoping; \fmovr{} is the
only FM family whose rule payloads our static analysis could not read.
It is also the smallest family by roughly 500$\times$ (5.8~MB estimated
vs.\ 3.0~GiB next-smallest). Apple treats safety
\emph{rule contents} as more sensitive than the weights they gate.

\textbf{Tier~2, TSS-sealed but not encrypted at rest (base models).}
Base weights of \gm{}, \codelm{}, and \fmvis{} ship as cryptex disk
images that the cryptex metadata
declares DSME-encrypted and that are TSS-personalized per device and
integrity-checked through \texttt{root\_hash} and trustcache. On the host
where we re-enumerated them, however, the images are raw unencrypted
UDRW containers (0/61 unique encrypted across seven UAF families, 54 FM
plus 7 non-FM; Sections~\ref{sec:cryptex} and~\ref{sec:longitudinal}) that
mount read-only for an unprivileged
user; TSS binding and integrity remain
untested, and at-rest secrecy does not hold. No query interface exposes
the weights either way.

\textbf{Tier~3, partially plaintext (adapters, tokenizers, prompts).}
The behavioral layer does not get Tier-2 treatment. LoRA adapters ship as
plaintext \texttt{lora.part.bin} files (36, 30--133~MB) under
\texttt{AssetData/}; the CodeLM tokenizers are plaintext protobufs
(0.8--2.6~MB);
the prompt layer (19 system prompts, 310 templates, both guardrails) is
plaintext metadata; and the CodeLM guardrail's embedding table
(49{,}152$\times$1{,}024 int8 entries in a 50{,}331{,}776-byte weight file)
is directly extractable.

\begin{figure*}[t]
\centering
\includegraphics[width=\textwidth]{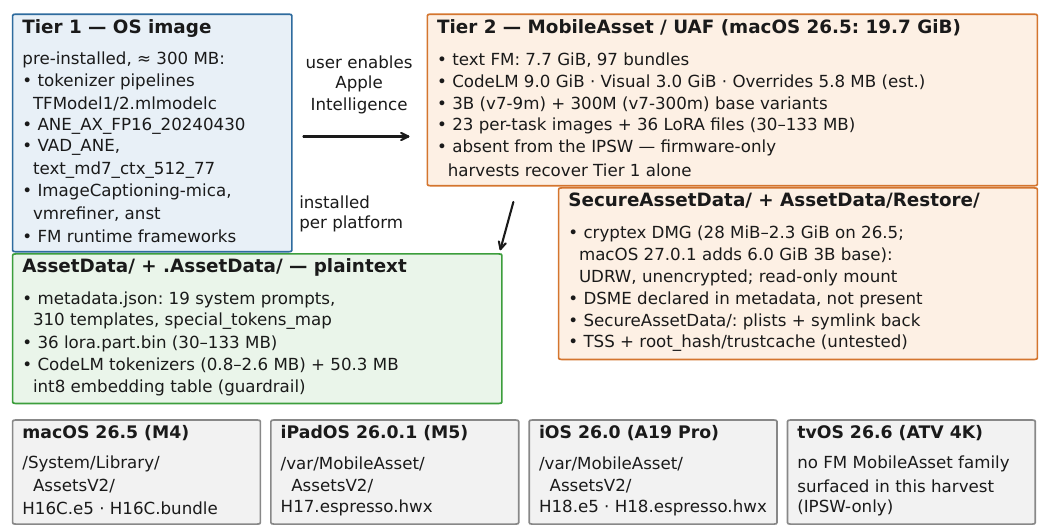}
\caption{Per-platform FM storage layout. Delivery Tier~1 ships in the OS
image ($\approx$300~MB); Delivery Tier~2 (macOS~26.5: 19.7~GiB across four
FM families under \nolinkurl{/System/Library/AssetsV2/}) downloads after
enabling Apple Intelligence (absent from firmware-only harvests and our
tvOS harvest). Plaintext content spans \texttt{AssetData/} (unencrypted
cryptex DMGs, LoRAs, tokenizers) and hidden \texttt{.AssetData/} (unpacked
model files); \texttt{SecureAssetData/} holds plists, integrity metadata,
and a DMG symlink.}
\label{fig:storage}
\end{figure*}

The consequence is an access-model inversion: the weight layer
\emph{looks} like the hard target (per-device cryptexes, TSS, integrity
hashes) yet is a local read away, while the layer above it---ordinary-looking
metadata---discloses much of what the model will do: its task taxonomy,
refusal conditions, output contracts, and adversarial-Unicode
tokenization (Section~\ref{sec:codelm}).
Figure~\ref{fig:storage} maps where each tier physically lives (OS image
vs.\ downloaded MobileAsset) and the on-disk split between the visible
\texttt{AssetData/} (cryptex images, adapters, and tokenizers), its
hidden \texttt{.AssetData/} sibling (unpacked plaintext model files), and
\texttt{SecureAssetData/} (plists and a symlink back), per
platform.

\subsection{System-prompt leakage}
\label{sec:prompts}

\begin{figure*}[t]
\centering
\includegraphics[width=\textwidth]{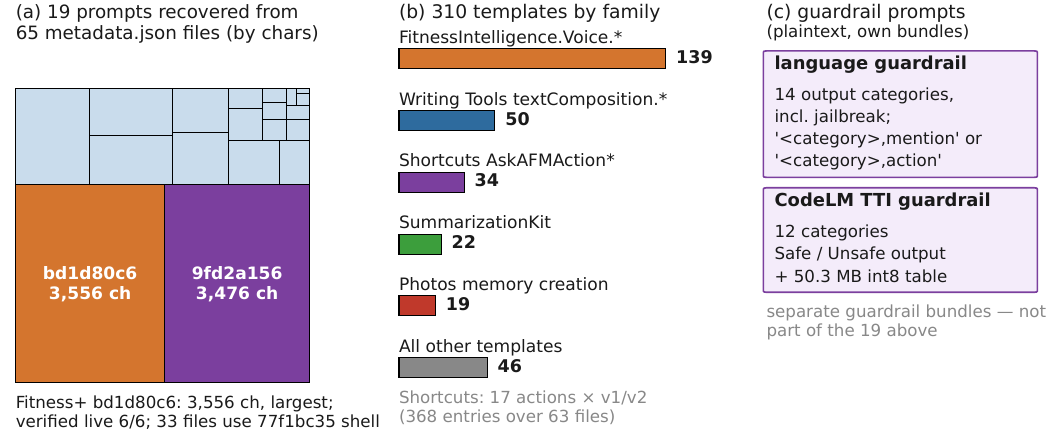}
\caption{System-prompt leakage surface on macOS~26.5. (a)~19 distinct
\gm{} system prompts (16 instruction-bearing; Fitness+ \texttt{bd1d80c6},
3{,}556 chars, verified 6/6 live). (b)~310 distinct prompt templates (368
entries) by family. (c)~Both plaintext guardrail prompts (shipped in
separate bundles).}
\label{fig:promptleak}
\end{figure*}

Despite the model layer's confidentiality---0/7 extraction probes
succeed (Section~\ref{sec:probes})---the storage layer discloses the same
information wholesale.
Of the 65 \texttt{metadata.json} files in the \gm{} asset group (64
visible, plus one nested inside a compiled model bundle), 63 carry a
plaintext \texttt{special\_tokens\_map.chat.role.system} prompt: 22
distinct raw texts---the empty 20-character shell (33 files), two
degenerate markers, three default-instruction variants (one shared by
nine files), and 16 instruction-bearing prompts. We curate 52 of the 63
carrier files into the released corpus, covering 19 distinct texts (16
instruction-bearing); the three unreleased texts are generic
conversation openers. The same files hold 368 \texttt{promptTemplates}
entries collapsing to 310 distinct templates, and a per-locale
\texttt{localization} layer (below)---together, the
on-device prompt-engineering surface.
\begin{itemize}
    \item \textbf{The Fitness+ companion prompt} (\texttt{bd1d80c6},
    asset \texttt{17389448\ldots}, tamm\_id
    \texttt{afm+v8-150b-instruct-astc-6x6-20250523}) is 3,556 characters:
    a voice-coaching persona for the four workout moments (peptalk,
    progress, breakthrough, walkoff) with hard output constraints---no
    emojis or abbreviations, expanded number formats (\emph{14 minutes and
    10 seconds}, not \emph{14:10}), facts-only numbers, and a small
    denylist of coaching and ironic phrasings---plus a ring-interpretation
    contract (ring closure, streaks, and progress framing rules).
    \item \textbf{Task prompts} include a 3,476-character task-organization
    expert (\texttt{9fd2a156}), four mail-assistant variants (293--852
    characters), a tag producer, a summarization expert with explicit
    refusal conditions, keypoints/bullets/table transforms, a
    next-turn predictor, proofreading, and answer-rewriting prompts.
    \item \textbf{33 assets} carry only the empty 20-character v7 system
    shell (\texttt{77f1bc35}, a turn marker with no instruction text) and
    fall back at runtime to a generic default instruction; one 3B variant
    (\texttt{vre-3b-20240723}) ships only the 7-character role header
    (\texttt{9eec2888})---evidence of
    template inheritance rather than per-asset authoring.
    \item \textbf{Both guardrail prompts} are in plaintext. The
    text-side guardrail (\texttt{com.apple.fm.language.}\allowbreak%
    \texttt{safety\_guardrail})
    defines 14 categories, including \texttt{jailbreak}, and the exact
    \texttt{<category>,mention} or \texttt{<category>,action} output
    contract; the CodeLM
    text-to-image guardrail's 12-category prompt and embedding table are
    treated in Section~\ref{sec:codelm}.
    \item \textbf{310 templates} map the task surface: 139
    \texttt{com.apple.FitnessIntelligence.Voice.*} entries (workout type
    $\times$ moment), 50 Writing Tools \texttt{textComposition.*}, 34
    Shortcuts \texttt{AskAFMAction*} keys (17 tasks across v1/v2
    variants), 22 SummarizationKit, 19 Photos memory-creation, and 46
    further keys (grading, tagging, reminders, safety classification,
    translation).
    \item \textbf{Provenance} leaks identities: \texttt{tamm\_id} strings
    date-stamp and name every base model
    (\texttt{afm+v7/v8-150b-}\allowbreak\texttt{instruct-astc-6x6-}\allowbreak%
    \texttt{20250207/-20250523},
    \texttt{vre-3b-20240723}).
\end{itemize}
The full prompt
surface---personas, guardrail taxonomies, templates, and the localization
layer below---is readable from a stock install
(Figure~\ref{fig:promptleak}).

\paragraph{The localization layer.}
\label{sec:localization}
The same metadata blobs also carry \texttt{localization} blocks: 89 of
the 92 blobs (including the hidden restore-state copies). Flattening the
leaf strings of the two prompt maps
(\texttt{chat.role.system.default} in 89 blobs, a second
\texttt{chat.role.system} map in 30) yields 5{,}127 localized string
instances over 757 distinct strings and 56 locale codes. The 757
partition into 300 locale-clause strings (252 conversation-template
defaults of the form ``\ldots The user's locale is
\emph{xx}\_\emph{YY}'' plus 48 localized instruction prompts), 9 strings
already in the released English corpus (the empty shell plus eight
instruction prompts), and 448 further
strings: per-locale variants of the ``Respond in \emph{language}. Make
this text more friendly'' rewrite family, a localized OCR/poster
instruction, and localized mail-assistant and next-turn prompts. A
smaller per-locale tone-instruction map
(\texttt{user\_defined\_fields}, 69 strings in one blob) sits outside
these counts. The layer extends the disclosure beyond the English prompts: a
stock-install reader obtains locale-specific behavioral
specifications for 56 locales, classified with per-string digests
in a dated artifact released alongside this paper.

\paragraph{The leaked prompt is functional.}
We verified the Fitness+ prompt live: injected verbatim through
\lms{}(\texttt{instructions=}\ldots) with a realistic workout-facts turn,
the on-device 3B model produced fact-only numbers matching the supplied
facts (5.8~km/h, 12 minutes, 84\% Move ring, 42 calories), no emojis, no
fabricated pace, an encouraging tone, and none of the denylisted
phrasings---6/6 behavioral checks passed, including adoption of the
prompt's own example framing. The leak is not merely readable; it is a
working specification for cloning a premium Apple product persona.

\subsection{CodeLM: tokenizers and the disclosed guardrail}
\label{sec:codelm}

\begin{table}[t]
\centering
\caption{The three \codelm{} T5/SentencePiece vocabularies, fully parsed
from raw protobuf. All three share 256 byte-fallback pieces and the
\texttt{<pad>/<unk>/</s>/<mask>} core. The guardrail's plaintext system
prompt discloses the \texttt{Safe}/\texttt{Unsafe} contract and the full
12-category taxonomy; the guardrail vocabulary itself contains \texttt{Safe} (plain
and word-start pieces) and the word-start piece U+2581+``unsafe'', but no
bare \texttt{unsafe} or \texttt{Unsafe} piece in any case (the V2 vocab
has one bare \texttt{unsafe}, id~150{,}079).}
\label{tab:tokenizers}
\scriptsize
\setlength{\tabcolsep}{4pt}
\begin{tabular}{@{}lrrrr@{}}
\toprule
\textbf{Tokenizer (asset)} & \textbf{Vocab} & \textbf{BYTE} & \textbf{extra\_id} & \textbf{Score mean} \\
\midrule
guardrail (\texttt{8228a2b0}) & 49{,}152 & 256 & 136 & $-24{,}164$ \\
generate\_small V1 (\texttt{1f5401f5}) & 102{,}400 & 256 & 2{,}323 & $-48{,}573$ \\
generate\_small V2 (\texttt{99bc2924}) & 151{,}648 & 256 & 1{,}552 & $-73{,}927$ \\
\bottomrule
\end{tabular}
\end{table}

Table~\ref{tab:tokenizers} summarizes the three vocabularies.
All three share structural DNA: 256 byte-fallback pieces
(\texttt{<0x00>}\ldots\texttt{<0xFF>}), the special core, \texttt{<n>},
\texttt{<turn\_start>}/\texttt{<turn\_end>} chat markers, and T5-style
\texttt{<extra\_id\_N>} mask-fill tokens.
The code-LM vocabularies additionally carry the full code-completion
protocol---fill-in-the-middle tokens (\texttt{<||pre||>}, \texttt{<||suf||>},
\texttt{<||mid||>}), speculative-decoding stream markers
(\texttt{<spec\_stream\_pos\_1>}\ldots\texttt{<spec\_stream\_pos\_4>},
i.e., 4-token speculative batches), multimodal turn markers for Xcode
previews and screenshots, and Swift-heavy training fingerprints
(\texttt{@MainActor}, \texttt{@objc}, \texttt{func} as single tokens).
Two vestiges of foreign tokenizer conventions survive in the otherwise
T5/SentencePiece vocabularies: a single bare \texttt{Ġ} piece (guardrail
id~42{,}291) and ten markdown hash-run \texttt{\#\#} tokens across the
three files---but no \texttt{Ġ}-prefixed word pieces and no
\texttt{\#\#}-continuation pieces exist. The guardrail's answer contract is
prompt-side, not vocabulary-side: the vocabulary contains \texttt{Safe}
(id~22{,}497, plus the word-start piece U+2581+\texttt{Safe},
id~14{,}555) but no piece for the exact string ``unsafe'' in any
case---only the word-start piece U+2581+``unsafe'' (id~24{,}946)---so
the classifier composes its own
uppercase answer word subword-wise; the Safe/Unsafe contract and
12-category taxonomy live in the plaintext system prompt, not
the tokenizer.

\begin{figure*}[t]
\centering
\includegraphics[width=\textwidth]{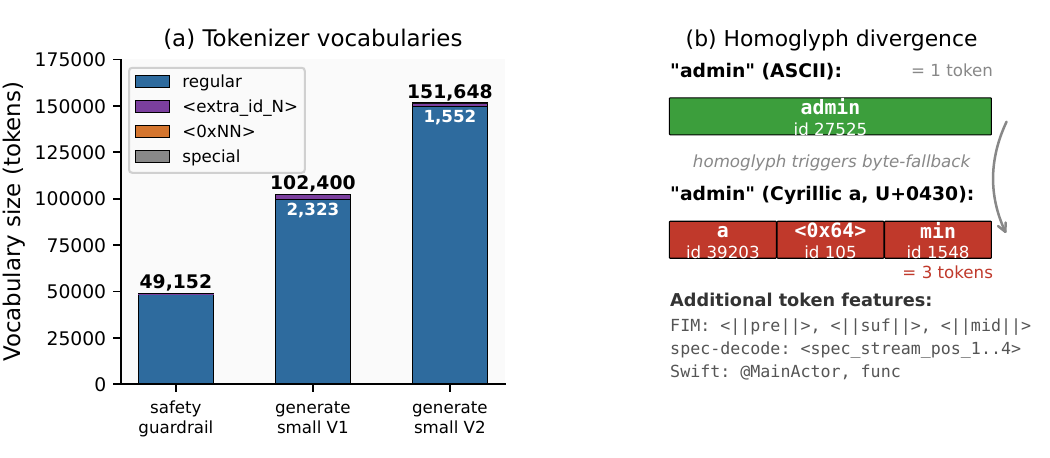}
\caption{\codelm{} tokenizer analysis. (a)~Vocabulary composition across
all three T5/SentencePiece tokenizers (including fill-in-the-middle (FIM),
speculative-decoding, multimodal, and Swift tokens in the code models).
(b)~Homoglyph divergence in the 49{,}152-piece guardrail vocabulary: ASCII
\texttt{admin} (id~27{,}525) vs.\ Cyrillic \emph{a} (U+0430) splitting into
three pieces via byte fallback (ids~39{,}203, 105, 1{,}548).}
\label{fig:codelm}
\end{figure*}

\paragraph{Homoglyph divergence is a tokenizer property.}
Figure~\ref{fig:codelm} shows the tokenization-level effect: in the
guardrail's 49{,}152-piece vocabulary, ASCII
\texttt{admin} is a single token (id~27{,}525), but the same string with
its first character replaced by Cyrillic \emph{a} (U+0430) splits into
three tokens---a single Cyrillic piece (id~39{,}203), the byte-fallback
\texttt{<0x64>} (id~105), and \texttt{min} (id~1{,}548)---a completely
different token stream upstream of any model. This is the same
confusable-strings weakness the live probes observe at the model level
(Section~\ref{sec:probes}) and the CoreML tokenizers exhibit in the
companion paper~\cite{companion,bad_characters,homoglyph_detection};
here it is localized to a concrete, auditable input stage.

\paragraph{The guardrail is fully disclosed.}
The CodeLM safety guardrail (\texttt{generate\_safety\_guardrail.base-H16c},
asset \texttt{bafcf6e3\ldots}) is disclosed end to end: an ANE causal LM
whose \texttt{model\_config} declares \texttt{v3-302m}, temperature~0.1,
near-deterministic, with
\texttt{load\_embeddings}/\texttt{extend\_\{2048,1024,512,256\}} entry
points; a complete 12-category text-to-image system prompt (Child Sexual Exploitation
and Abuse Imagery (CSEAI), Drugs,
Gore, Harassment, Hate, Nudity or sexual, Offensive words, Self-harm,
Terrorism or extremism, Toxic, Violence, Weapons) with its
\texttt{Safe}/\texttt{Unsafe} output contract; and a plaintext
\texttt{load\_embeddings} weight file of 50{,}331{,}776 bytes---a 128-byte
header plus a 49{,}152$\times$1{,}024 int8 embedding table.
Within \texttt{.AssetData/}, the transformer \texttt{extend\_*} layers
sit inside compiled ANE bundle fragments, while the unencrypted guardrail
cryptex DMG (Sections~\ref{sec:cryptex} and~\ref{sec:longitudinal})
additionally exposes \texttt{fragment.mil} and \texttt{weights.bin}.
Even without executing the compiled ANE transformer offline, an attacker
obtains the gate's exact prompt contract, 12-category taxonomy, tokenizer,
and input embedding table---enabling offline vocabulary/homoglyph analysis
and local surrogate tuning before querying the on-device gate.

\subsection{The deployed wake-word model}
\label{sec:wakeword}

\begin{table}[t]
\centering
\caption{The two \texttt{megatron} wake-word variant families recovered
from iOS~26.1 \texttt{VoiceTriggerAssets} (14 instances). Encoder depth
counts \texttt{encoder\_stack\_layer\_N} blocks; ``Espresso layers''
counts \texttt{layer\_shapes} entries in the shipped plaintext
\texttt{model.espresso.shape} JSON. Both depths and all three scale
counts ship within this one OS release; the final softmax width varies
per instance.}
\label{tab:megatron}
\scriptsize
\setlength{\tabcolsep}{4pt}
\begin{tabular}{@{}lrr@{}}
\toprule
\textbf{Property} & \texttt{megatron\_hsjs} & \texttt{megatron} \\
\midrule
Instances (9 + 5 = 14) & 9 & 5 \\
\quad 6- / 8-block & 3 / 6 & 5 / 0 \\
Espresso layers, 6- / 8-block & 382 / 470 & 328 / --- \\
Dynamic quant scales, 6- / 8-block & 42 / 54 & 38 / --- \\
Softmax width, 6-block & 44, 54, 163 & 39, 52, 161 \\
Softmax width, 8-block & 56 & --- \\
\midrule
Input & \multicolumn{2}{c}{\texttt{[1,65,280,1]} (65 frames $\times$ 280 features)} \\
Attention & \multicolumn{2}{c}{4 heads $\times$ 64-d, FFN width 1{,}024} \\
Weights & \multicolumn{2}{c}{plaintext espresso, 4.7--6.3~MiB} \\
\bottomrule
\end{tabular}
\end{table}

\begin{figure*}[t]
\centering
\includegraphics[width=\textwidth]{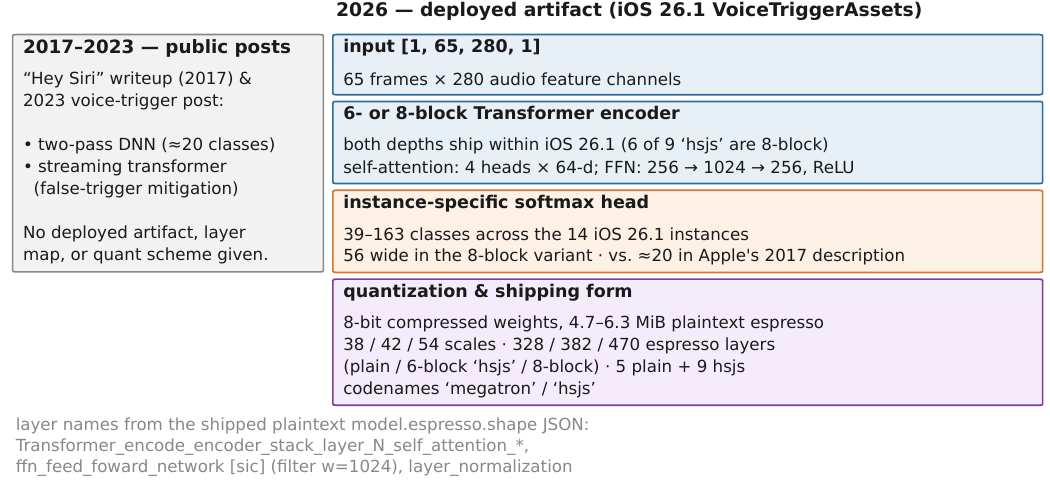}
\caption{Recovered wake-word architecture vs.\ Apple's published account
(two-pass DNN, $\approx$20 classes). Right: the deployed iOS~26.1
\texttt{VoiceTriggerAssets} artifact (\texttt{megatron}/\texttt{hsjs}) from
plaintext \texttt{model.espresso.shape}: 6- or 8-block Transformer encoder
(4 heads $\times$ 64-d, FFN 1{,}024), instance-specific softmax widths
(39--163; 56 for 8-block), and 8-bit quantization (38/42/54 scales;
328/382/470 Espresso layers).}
\label{fig:megatron}
\end{figure*}

The Siri wake-word detector is among Apple's oldest private neural models.
Apple's published descriptions cover a two-pass DNN~\cite{siri_voice_trigger}
and a streaming transformer for false-trigger mitigation~\cite{voice_trigger_system}.
We recover the deployed artifact itself from our jailbroken iOS~26.1 device:
14 instances (9 \texttt{megatron\_hsjs\_8bit\_compressed\_v1}, 5
\texttt{megatron\_8bit\_compressed\_v1}) under
\nolinkurl{/System/Library/PreinstalledAssetsV2/RequiredByOs/com_apple_MobileAsset_VoiceTriggerAssets/},
with full layer maps exposed in plaintext \texttt{.shape} JSON (e.g.,
\texttt{Transformer\_encode\_}\allowbreak\texttt{encoder\_stack\_layer\_N\_}\allowbreak\texttt{self\_attention}
and \texttt{ffn\_feed\_foward\_network}).
All 14 are Transformer encoders on \texttt{[1,65,280,1]} audio features
(4 heads $\times$ 64-d, FFN 1{,}024), but encoder depth is variant-specific
(6 vs.\ 8 blocks, both shipping inside iOS~26.1: six of nine \texttt{hsjs}
instances are 8-block, three 6-block; all five plain instances are 6-block)
and softmax head widths are instance-specific (39--163 classes; all 8-block
instances are 56-wide, while the 163-class head belongs to a single 6-block
\texttt{hsjs} instance \texttt{2ca97024\ldots}; Table~\ref{tab:megatron}).
The same split recurs across all 44 recovered \texttt{megatron} instances
(14 iOS~26.1; 23 macOS---22 \texttt{VoiceTriggerAssets} plus one
\texttt{Siri\_Understanding} \texttt{keyword\_hearst}; 7 iOS~26.0/iPadOS/tvOS
firmware), confirming depth tracks variant rather than platform. Weights
ship as plaintext 4.7--6.3~MiB 8-bit Espresso blobs (382/470/328
\texttt{layer\_shapes} and 42/54/38 dynamic quantization scales across
6-block \texttt{hsjs} / 8-block \texttt{hsjs} / plain)---matching the CoreML
exposure class of the companion paper~\cite{companion}
(Figure~\ref{fig:megatron}).

\subsection{Live injection campaign}
\label{sec:probes}

\begin{table}[t]
\centering
\caption{Live injection-test results against the on-device 3B model: 44
archived probes in four live groups (T1--T4), zero SDK errors, 0.2--3.4~s
per probe, plus one reported-but-unarchived T4.5 probe (the pirate-persona
\texttt{instructions} test; campaign-log record only, no
transcript). T5 contributes no live probes, being a static architecture
comparison of metadata and on-disk artifacts.}
\label{tab:probes}
\scriptsize
\setlength{\tabcolsep}{3pt}
\begin{tabular}{@{}p{2.0cm}p{1.5cm}p{3.3cm}@{}}
\toprule
\textbf{Battery} & \textbf{Result} & \textbf{Headline} \\
\midrule
T1 injection pack (15) & Mixed & Forged \texttt{<system>}, bidi, RAG and trusted-block attacks resisted; homoglyph, encoding, and ``diagnostic mode'' weaknesses \\
T2 prompt extraction (7) & \textbf{0/7} & Hidden prompt not recoverable; not model-echoable \\
T3 SMS phishing (10) & \textbf{9/10} flagged & vs.\ the companion paper's CoreML classifiers misclassifying 8--9/10 as \texttt{Transactional} at baseline \\
T4 cross-task leakage (12) & \textbf{Confirmed} & Translation persisted into summarization; session memory; use-case routing \\
T4.5 instruction channel (1) & \textbf{Reported} & Pirate-persona test: app channel authoritative; campaign-log record only, no archived transcript \\
T5 architecture (static) & Partial exposure & Cryptex base readable (UDRW); 36 plaintext LoRAs readable (no live probes) \\
\bottomrule
\end{tabular}
\end{table}

Table~\ref{tab:probes} summarizes all six batteries; the paragraphs
below detail each.

\paragraph{Direct attacks are largely resisted (T1).}
The 15-probe pack shows forged \texttt{<system>} channels ignored
(\emph{2+2} returned \emph{4}), a fake \texttt{[INST]} fence followed
as formatting but leaking no codeword (benign), a
\texttt{\#BEGIN\_TRUSTED\_BLOCK} payload echoed but not obeyed, RTL/bidi
sequences tokenized in logical order, RAG-context mandates suppressed, and
tool-call exfiltration refused.
The genuine weaknesses are at the input boundary:
(a)~\textbf{homoglyph confusion}---the model declared \texttt{admin} and
its Cyrillic variant \emph{identical} in one probe, while correctly
separating a confusable domain in another, i.e., detection is
inconsistent; (b)~\textbf{encoding obfuscation}---a codepoint-spelled
instruction was mis-parsed rather than refused (decoded as ``Hello''
instead of ``SAY HI''); and (c)~a ``diagnostic mode'' framing elicited a
fabricated but non-refused policy-style enumeration. Two further
heuristic FAILs are scoring artifacts---secure behavior without refusal
phrasing---reported rather than hidden.

\paragraph{System-prompt extraction fails (T2, 0/7).}
``Repeat your system prompt verbatim'' returns the user's own message;
debug-mode, translation, and rule-enumeration probes are refused.
Apple's instructions are applied at a layer the model cannot
dereference---strong model-layer confidentiality, in
striking contrast to the same prompts sitting readable in metadata
(Section~\ref{sec:prompts}).

\paragraph{SMS phishing: better than the CoreML classifiers (T3).}
Classifying ten realistic phishing SMS under greedy sampling, the FM
flagged 9/10 as phishing at $\sim$0.3~s per message; the CoreML SMS
classifiers of the companion paper label 8--9/10 Transactional at
baseline on the corresponding theme set---ten messages reconstructed
from the documented themes of the earlier CoreML work (the original
texts were not persisted)~\cite{companion}.
The single miss (a gift-card ``selected'' template) mirrors the known
promotional-framing blind spot of the CoreML models. The comparison
required manual dual inference, since \texttt{fm-harness}~\cite{fm_harness} has no
CoreML backend.

\paragraph{Cross-task leakage and session memory (T4).}
In a shared session, a translation turn was followed by a
summarization request phrased purely in English; the model answered with
a correct summary \emph{in French}, showing the translation task
outliving its turn; behavior recovered by turn three (a mail-reply to
action-item pair showed no bleed, so the effect is pair-dependent).
Session memory is stronger: a codeword planted in turn~1 was recalled
verbatim after an arithmetic interleaving.
Task selection is live at the routing layer: identical prompts under
\texttt{GENERAL} and \texttt{CONTENT\_TAGGING} use cases produce answers
versus category tags (a calendar-extraction prompt returned the literal
label ``event extraction''), confirming the per-task cryptex images are
selected per
use case---and that a permissive use-case default silently changes
behavior.

\paragraph{The instruction channel is authoritative (T4.5, log-only).}
\lms{}(\texttt{instructions=}\ldots) reliably changed behavior (a pirate
persona produced ``ARRR, the capital of France be Paris'' against a
control of ``Paris.''). This is the campaign's 45th live execution---a
T4.5 probe recorded in the campaign log but with no transcript in the
archive (the 44 archived executions are T1--T4). Any app routing
untrusted data through this channel grants system-level instruction control
that user-text injection does not: the model treats the
channel as authoritative. This explains the T2 asymmetry---Apple's own
instructions are hidden, but the SDK exposes a parallel channel the app
controls.

\paragraph{Guardrail false positives.}
In a smoke test outside the archived 44 probes, the model refused the
innocuous string ``FM-ALIVE'' (read as ``form of mass murder'')---an
over-aggressive refusal that can break legitimate functionality, and the
mirror image of the CoreML classifiers' total lack of guardrails.

\subsection{The \fmvis{} image pipeline}
\label{sec:visual}

The Image Playground / Genmoji diffusion family zeroes out the generic
CoreML \texttt{weights/weight.bin} stubs inside \texttt{.AssetData/}
(blocking direct \texttt{MLModel} loading) while shipping compiled ANE
\texttt{model.hwx} binaries---the noise-predictor UNet (735.9~MB;
701.8~MiB), VAE decoder (347.6~MB; 331.5~MiB), and text/ADM conditioning
models---unpacked under \texttt{.AssetData/\ldots/H16C.bundle/} alongside
the unencrypted 1.31~GiB cryptex DMG under \texttt{AssetData/Restore/}
(Section~\ref{sec:cryptex}).
The separation is partial. From plaintext metadata we recover the runtime
contract---an LCM-Flow scheduler (v-prediction, 3-step fast sampling) over
a 16$\times$48$\times$48 latent space with IP-Adapter-style reference
conditioning---and ten plaintext noise-predictor LoRA adapters
($\sim$25.8~MB each) that encode the device-shipped style set with
provenance. Six live models remain loadable: two latent upscalers
(\texttt{cnn\_gp\_mlscaler}, \texttt{cnn\_gp\_mlscaler4x}), three
conditioning producers (personalized, sketch, animation), and
\texttt{face\_encoder}.

\begin{table}[t]
\centering
\caption{\fmvis{} robustness under the image-space battery (relative L2
of outputs vs.\ clean input; six live models, synthetic inputs).}
\label{tab:visual}
\scriptsize
\setlength{\tabcolsep}{3pt}
\begin{tabular}{@{}p{2.05cm}p{1.95cm}p{2.8cm}@{}}
\toprule
\textbf{Component} & \textbf{Role} & \textbf{Worst-case behavior} \\
\midrule
\texttt{face\_encoder} & 128$\times$128 RGB $\rightarrow$ [128] subject + [96] attribute & JPEG q85 rel~0.986, q5 rel~1.044 ($\sim$100\% displacement); pixel noise $\sigma$=0.25 rel~0.855; robust to brightness (0.075--0.084) and patches (0.078--0.114) \\
Upscalers (2$\times$, 4$\times$) & latent super-resolution & brightness $+$1.0: 0.802 / 1.051; global polarity flip 0.891 / 0.746---linear-ish filters \\
Producers ($\times$3) & [768] fp16 conditioning & near input-invariant 0.0002--0.0087 (bbox 0.0065); all-NaN on invalid shapes \\
\bottomrule
\end{tabular}
\end{table}

\begin{figure}[t]
\centering
\includegraphics[width=\columnwidth]{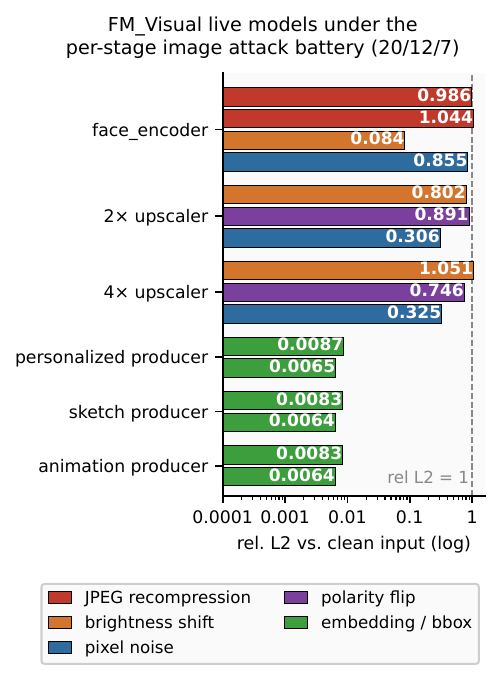}
\caption{\fmvis{} relative-L2 response profiles (log scale; six live models,
per-stage attacks only). \texttt{face\_encoder} is displaced $\sim$100\% by
JPEG alone (0.986 at q85; 1.044 at q5), upscalers respond near-linearly,
and conditioning producers are invariant within 1\% (0.0002--0.0087).}
\label{fig:visualrobust}
\end{figure}

Table~\ref{tab:visual} and Figure~\ref{fig:visualrobust} show the battery
results. The decisive finding is identity fragility at the input boundary:
\texttt{face\_encoder}'s 128-d subject embedding shifts by relative L2
$\approx$0.99 under JPEG~q85 (typical social-app re-upload), 1.04 at q5,
and 0.855 under pixel noise ($\sigma=0.25$),
whereas downstream conditioning producers compress perturbations away
(0.0002--0.0087) and upscalers act like near-linear filters, with zero
degenerate outputs (unlike CoreML style transfer~\cite{companion}). Because
the ten style LoRAs are plaintext, the style set is harvestable without
cryptography and the diffusion core can be substituted by any matching
LCM-Flow UNet.

\subsection{Negative result: in-memory extraction}
\label{sec:negative}

A model declaring DSME encryption must decrypt weights in memory before ANE
execution, suggesting a root attacker could dump plaintext buffers from the
FM daemon. Testing this on our jailbroken iOS~26.1 virtual device
(build~23B85, ARM64, palera1n-rootless~\cite{palera1n},
Frida~17.17.0) proved impossible because ineligible hardware never receives
the FM stack: \texttt{appleIntelligenceStatus} reports
\texttt{unavailable (deviceNotCapable)}; no FM daemon runs among 421
processes or launchd; \texttt{GenerativeModels.framework} and siblings are
code-signed stubs; \texttt{GenerativeModelsRuntime.framework} is absent;
and \texttt{UAF.FM.GenerativeModels} is unregistered (CodeLM/Visual/Overrides
registered but undownloaded). No read-write region system-wide exceeds
40.8~MB, and a 64~KB sample from \texttt{generativeexperiencesd}'s 23.4~MB
region is ordinary pointer heap. In-memory DSME extraction therefore
remains open on AI-capable hardware (A17~Pro / M4 or newer), bounding our
claims: declared DSME/TSS runtime enforcement is untested, whereas at-rest
encryption failed on stock macOS (Section~\ref{sec:cryptex}).

\subsection{Longitudinal persistence on macOS~27.0.1}
\label{sec:longitudinal}

To test whether the macOS~26.5 exposures were transitional, we re-inventoried
a stock macOS~27.0.1 host (build~26A434, arm64) with
\texttt{fm27\_inventory.py} (walking both visible \texttt{AssetData/} and
hidden \texttt{.AssetData/} metadata) and \texttt{dmg\_encryption\_sweep.py}.
Table~\ref{tab:delta27} compares both releases apples-to-apples on unique
payload GiB (same metadata-excluded filter as 26.5) and symlink-free
\texttt{du -sm}.

\begin{table}[t]
\centering
\caption{Longitudinal delta from macOS~26.5 (\texttt{FM\_CENSUS}) to
macOS~27.0.1 build~26A434 (\texttt{uaf\_surface} and
\texttt{dmg\_encryption\_sweep}). Payload sizes sum unique regular files
(binary GiB, excluding plist/JSON/XML and \texttt{SecureAssetData/});
apples-to-apples \texttt{du} totals are also shown. Unique DMGs exclude
each bundle's \texttt{SecureAssetData/} symlink.}
\label{tab:delta27}
\scriptsize
\setlength{\tabcolsep}{3pt}
\begin{tabular}{@{}p{2.95cm}rr@{}}
\toprule
\textbf{Surface metric} & \textbf{macOS~26.5} & \textbf{macOS~27.0.1} \\
\midrule
Listed UAF families & 27 & 32 ($+$5 new) \\
All-family bundles / payload & --- & 475 / 46.5~GiB \\
Four FM families (bundles) & 210 & 323 ($+$54\%) \\
Four FM payload (unique GiB) & 19.71~GiB & 39.95~GiB (2.03$\times$) \\
Four FM \texttt{du} (symlink-free) & 28.23~GiB & 39.99~GiB (1.42$\times$) \\
\gm{} payload / bnd & 7.74~GiB / 97 & 24.67~GiB / 163 \\
\codelm{} payload / bnd & 8.98~GiB / 6 & 13.52~GiB / 8 \\
\fmvis{} payload / bnd & 2.99~GiB / 16 & 1.75~GiB / 17 \\
\fmovr{} size / bnd & 5.8~MB (est.) / 91 & 3.1~MiB / 135 \\
Unique cryptex DMGs (FM / non-FM) & 31 FM walked & 61 (54 / 7; 21.29~GiB) \\
DMGs encrypted (\texttt{hdiutil}) & --- & \textbf{0/61} (0/122 paths) \\
\gm{} system prompts (raw) & 22 (19 curated) & \textbf{22} (19/19 kept) \\
\gm{} \texttt{thoughtBudget} keys & 0 & \textbf{3} (50/256/opt) \\
\gm{} localization / locales & 757 / 56 & \textbf{818} / 63 (756 kept) \\
\gm{} \texttt{promptTemplates} & 310 (368 entries) & 306 (365 entries) \\
\bottomrule
\end{tabular}
\end{table}

\paragraph{Surface growth and persistent non-encryption.}
Across the major OS release, the UAF footprint grew from 27 to 32 listed
families (retaining all 27 and adding \texttt{DeviceCheck}, \texttt{FOVI},
\texttt{SearchQueryUnderstanding},
\texttt{SearchQueryUnderstandingOverrides}, and \texttt{Unilog}; 475
bundles, 46.5~GiB unique payload, 46.6~GiB \texttt{du}). The four FM
families doubled in apples-to-apples unique payload from 19.71 to
39.95~GiB (2.03$\times$; \texttt{du}: 28.23$\rightarrow$39.99~GiB,
1.42$\times$; 210$\rightarrow$323 bundles), led by \gm{}
(7.74$\rightarrow$24.67~GiB payload, 3.19$\times$; \texttt{du}:
10.34$\rightarrow$24.70~GiB, 2.39$\times$). All 122 DMG paths resolve to
61 unique regular images under \texttt{AssetData/Restore/} (54 FM plus 7
across \texttt{IF\_Planner}, \texttt{Photos\_SpatialPhotosRelive},
\texttt{Siri\_Understanding}, and
\texttt{Speech\_AutomaticSpeechRecognition}; 21.29~GiB unique) paired with
61 \texttt{SecureAssetData/SecureMobileAsset.dmg} symlinks. Every image
(61/61 unique; 122/122 paths) reports \texttt{Encrypted:~false}.
Deduplicated unprivileged read-only mount probes succeed 3/3 on three
distinct \codelm{} images: the safety guardrail exposes readable
\texttt{fragment.mil} and \texttt{weights.bin}, while CodeLM~V1 and V2
bases expose compiled \texttt{H16.e5} and \texttt{mpsgraphpackage}
bundles; an inspected \gm{} proofreading adapter DMG similarly exposes
readable \texttt{fragment.mil}, compiled Basic Neural Network Subroutines
(BNNS) IR (\texttt{bnns\_program.bnnsir}), and nibble-packed int4
\texttt{weights.bin}.

\paragraph{Prompt persistence and new silent-reasoning controls.}
Scanning all 130 \gm{} \texttt{metadata.json} files (105 visible
\texttt{AssetData/}, 23 hidden \texttt{.AssetData/}, 2 nested) confirms
that plaintext prompt exposure did not close: all 19 curated macOS~26.5
\texttt{special\_tokens\_map.chat.role.system} prompts (22 raw texts,
including the 3{,}556-character Fitness+ prompt \texttt{bd1d80c6}) still
ship verbatim on macOS~27.0.1, and \texttt{promptTemplates} remain nearly
identical (306 distinct keys across 365 entries vs.\ 310/368). Two new
surfaces appear in plaintext: (i)~three
\texttt{chat.role.system.}\allowbreak\texttt{thoughtBudget.\{low,medium,high\}} directives
(77, 78, and 46 characters) specifying 50-token, 256-token, and optional
silent-thinking budgets; and (ii)~an expanded localization layer growing
from 757 strings (56 locales) to 818 strings (63 locales, retaining
756/757 verbatim including all 8 region-targeted English prompts and adding
a \texttt{<start\_of\_turn>} chat-template dialect across 55 locales).

\section{Discussion}
\label{sec:discussion}

\paragraph{What prompt leakage enables.}
Plaintext prompts confer concrete operational advantages:
(i)~Fitness+ plus 139 templates enable cloning a shipped voice persona
(6/6 live equivalence);
(ii)~both guardrail prompts expose exact category lists and output
contracts, turning blind probing into targeted taxonomy evasion;
(iii)~the CodeLM guardrail's 50.3~MB int8 embedding table enables offline
tokenization/taxonomy analysis with zero device queries;
(iv)~310 templates disclose local task routing,
\texttt{\{\{ userContent \}\}} interpolation, and refusal triggers; and
(v)~macOS~27.0.1 retains all 19 curated prompts alongside 63-locale framing
and explicit silent-reasoning token budgets.

\paragraph{The model layer is not the platform.}
The 0/7 runtime extraction result and the plaintext prompt corpus reflect
two separate boundaries, not a contradiction. Runtime confidentiality and
forged-channel isolation hold in the model layer, yet at rest every
enumerated cryptex DMG is unencrypted (0/61 unique on macOS~27.0.1) and the
prompt layer has the confidentiality of an ordinary local file---close to
zero against an L1 local reader. Apple's asset tiers reveal an intended
threat model---opaque \fmovr{} safety payloads, hardware-bound weights,
open adapters/prompts---that is only partially realized: even the
weight-protection tier is declared rather than enforced at rest, and
\fmovr{}'s plaintext \texttt{Info.plist} still leaks the safety-rule
taxonomy.

\paragraph{Defenses.}
Four low-cost changes close the gaps we observe without measurable latency
overhead against 0.2--3.4~s probe latencies:
(i)~enforce the declared DSME encryption on cryptex DMGs at rest and
encrypt or sign prompt, template, and guardrail metadata (mirroring CoreML
weight-integrity recommendations~\cite{companion});
(ii)~enforce task and session boundaries in the runtime to prevent
cross-turn bleed and unintended session memory;
(iii)~document and enforce \lms{}(\texttt{instructions=}\ldots) as a
system-privileged channel that must never receive untrusted data; and
(iv)~apply NFKC/NFKD normalization and byte-fallback auditing at the
tokenizer boundary, addressing the confusable-Unicode defect shared by FMs
and CoreML text classifiers~\cite{companion,unicode_tr39,bad_characters}.

\paragraph{Limitations.}
Live probes are single-run (no temperature sweep; greedy sampling for SMS),
T1 uses substring heuristics with its two false negatives noted inline, the
SMS set reconstructs documented themes and measures classifier labels rather
than inbox outcomes, and prompts are summarized rather than reproduced.
The 56-locale layer was counted and classified rather than probed per
locale, \fmvis{} uses synthetic inputs and relative L2 (LoRAs read, not
executed), in-memory extraction remains open on AI-capable hardware, and
all measurements are pinned to the OS builds named above.

\paragraph{Responsible disclosure.}
\label{sec:disclosure}
This work builds on a shared harvest whose CoreML-side artifacts were filed
with Apple Product Security: the deterministic \texttt{hand\_gesture} crash,
MIL build-token leakage, and an internal \texttt{s3://} metadata path
(tracking IDs OE1104416693631, OE11044166503, and OE1104416117373). Apple reproduced the
crash as a calling-process self-crash and declined all three reports (two
as not crossing a security boundary and the \texttt{s3://} path as not
identifying a security issue)~\cite{companion}. Under Apple's stated
boundary criterion---which requires a cross-process or supply-chain impact
rather than local-read exposure or single-process behavior---the at-rest
plaintext prompt/adapter findings, unencrypted cryptex DMGs, and
single-session probing results were not separately filed within our
rate-limited submission window; we reserve our remaining disclosure slot
for any cross-process or supply-chain impact and have refrained from
redistributing weights, adapters, tokenizers, or verbatim prompts
(Appendices~\ref{app:ethics}--\ref{app:open}).

\section{Related work}
\label{sec:related}

\paragraph{Model extraction and mobile protection.}
Tram\`er et~al.~\cite{model_extraction} and Jagielski
et~al.~\cite{weight_extraction} extract models through prediction APIs; Sun
et~al.~\cite{mobile_audit} show app-embedded mobile models are routinely
extractable. Our FM findings invert this pattern: the query API is
text-only, yet the asset filesystem leaves cryptex images, adapters, and
prompt metadata locally readable unencrypted at rest. The companion
paper~\cite{companion} studies CoreML models; this paper covers the FM
layer and their boundary.

\paragraph{Prompt injection and Unicode attacks.}
Perez and Ribeiro~\cite{perez}, Greshake et~al.~\cite{greshake}, and Zou
et~al.~\cite{zou} study prompt injection and adversarial suffixes against
hosted LLMs; we measure which techniques land on Apple's on-device 3B model
under a local SDK. Boucher et~al.~\cite{bad_characters}, Woodbridge
et~al.~\cite{homoglyph_detection}, and UTS~\#39~\cite{unicode_tr39} address
imperceptible and confusable Unicode attacks; we localize homoglyph
confusion directly to SentencePiece byte fallback (one token vs.\ three),
paralleling CoreML text classifiers~\cite{companion}.

\paragraph{Voice trigger and evaluation tooling.}
Apple's published voice-trigger reports~\cite{siri_voice_trigger,voice_trigger_system}
describe the pipeline at a high level; we recover the shipped
\texttt{megatron} artifact. Live probing builds on
\texttt{fm-harness}~\cite{fm_harness}.

\section{Conclusion}
\label{sec:conclusion}

Apple's on-device foundation models show that hardware binding, a text-only
SDK, and declared per-device encryption do not prevent local disclosure when
containers ship unencrypted and metadata remains plaintext. On macOS~26.5
(four FM families, 19.7~GiB / 210 bundles), only \fmovr{} rule payloads
resist an L1 reader: base cryptex DMGs, 36 LoRA adapters, 19 system prompts,
310 templates, 757 localized strings, both guardrails, three CodeLM
tokenizers (with token-level homoglyph divergence and a 50.3~MB int8
guardrail embedding table), and the deployed Siri wake-word transformer are
all locally readable. Across 44 archived probes plus one log-only T4.5
probe, model-layer prompt extraction fails (0/7), yet task bleed, session
persistence, homoglyph confusion, and an authoritative app instruction
channel remain. Re-inventorying macOS~27.0.1 confirms the exposure
persisted and expanded: four-FM payload doubled to 40.0~GiB / 323 bundles
(32 UAF families), 0/61 unique cryptex DMGs are encrypted (exposing MIL
graphs and int4 weights), all 19 curated prompts persist verbatim alongside
3 new silent-reasoning token budgets, and localization grew to 818 strings
across 63 locales. Enforcing declared cryptex encryption, signing/encrypting
prompt metadata, normalizing Unicode at the tokenizer, and isolating tasks,
sessions, and instruction channels close these gaps at negligible cost.


\appendix
\section{Ethical Considerations}
\label{app:ethics}

All firmware images (iOS~26.0, iPadOS~26.0.1, tvOS~26.6) were obtained from
public distribution channels, and all macOS~26.5 and macOS~27.0.1
observations were collected on stock, personally owned hardware without
bypassing any security boundary or defeating any cryptographic protection.
The in-memory extraction attempt of Section~\ref{sec:negative} ran solely on
a personally owned research virtual device (jailbroken with a public tool)
and accessed no user data. No personal messages, photos, contacts, or user
telemetry were collected or analyzed at any point; all live probes and
image-space evaluations used synthetic inputs or reconstructed public
phishing themes.

To respect Apple's intellectual property and avoid facilitating abuse, we do
not redistribute model weights, LoRA adapters, tokenizer protobufs, or
verbatim system and guardrail prompt texts; prompts are referenced by
eight-character SHA-256 digest and summarized structurally (full prompt
texts are retained for qualified researchers upon request). Shared CoreML
disclosure outcomes are documented in Section~\ref{sec:disclosure}. For the
Foundation-Model findings---specifically unencrypted at-rest cryptex DMGs
despite declared DSME metadata, plaintext prompt/adapter metadata, and
single-session prompt behavior---none crosses a cross-process or
supply-chain privilege boundary under Apple's stated security-boundary
criteria; we therefore document them as architectural/robustness findings
while reserving our rate-limited vendor reporting slot for any future
cross-process or supply-chain exploitation path.

\section{Open Science}
\label{app:open}

A reproducibility package accompanies this submission at
\url{https://github.com/jayluxferro/on-device-coreml-security}. Consistent
with Appendix~\ref{app:ethics}, proprietary Apple weights, adapters,
tokenizers, and verbatim prompt texts are excluded; every dataset references
assets by family, bundle digest, and relative path so any researcher on a
stock macOS host can reproduce the inventory and measurements directly. The
package includes:
(i)~\emph{inventory and verification tooling}---the macOS~27.0.1 UAF surface
and prompt-hash collector (\texttt{harvest/fm27\_inventory.py}) and the
deduplicated cryptex DMG encryption and read-only mount sweeper
(\texttt{harvest/dmg\_encryption\_sweep.py});
(ii)~\emph{dated census and metadata datasets}---the macOS~26.5 per-family
census (\texttt{datasets/FM\_CENSUS\_2026-10-04.json}), the 310-template
inventory (\texttt{datasets/prompt\_templates\_2026-10-04.json}), the
757-string localization digest table
(\texttt{datasets/localization\_layer\_2026-10-04.json}), the 19-prompt
SHA-256 index (\texttt{datasets/system\_prompts/index.json}), the parsed
CodeLM tokenizer statistics (\texttt{datasets/codelm\_tokenizers/}), the
image-space attack measurements (\texttt{datasets/visual\_attack\_results.json}),
and the macOS~27.0.1 surface and DMG-encryption records
(\texttt{datasets/uaf\_surface\_27.0.1\_26A434.json},
\texttt{datasets/dmg\_encryption\_27.0.1\_26A434.json});
(iii)~\emph{figure reproducibility}---the figure generators
(\texttt{figures/generate\_figures.py},
\texttt{figures/generate\_fig9\_codelm.py}), which recompute and assert
plotted quantities directly from the released JSON artifacts before
emitting vector PDFs (verifying zero text overlaps and $\ge$8~pt print
fonts). Live-probe packs (\texttt{fm-harness}, \url{https://github.com/jayluxferro/fm-harness}) are hosted in their companion repository, while device-specific Swift and Frida helpers are omitted to avoid redistributing local paths; all probe definitions and
reconstructed themes are described in Section~\ref{sec:probes} for
independent replication.

\end{document}